\documentclass[11pt,letterpaper]{article}
\usepackage[margin=1in]{geometry}
\usepackage[T1]{fontenc}
\usepackage{lmodern}
\usepackage{amsmath,amssymb}
\usepackage{array,booktabs,tabularx}
\usepackage{graphicx}
\usepackage[hidelinks]{hyperref}
\hypersetup{
  pdftitle={Simulating Ultrasound Brain Sensing Through the Human Skull: An Open-Source Framework for Wearable BCI Design},
  pdfauthor={Adam Cohen Hillel},
  pdflang={en}
}
\title{Simulating Ultrasound Brain Sensing Through the Human Skull:
       An Open-Source Framework for Wearable BCI Design}
\author{Adam Cohen Hillel\\
        \normalsize Independent researcher}
\date{December 2026}

\begin{document}
\maketitle

\begin{abstract}
Functional ultrasound uses changes in cerebral blood flow as an indirect measure of brain
activity. Which of these changes could a wearable brain-computer interface detect through
the human skull? We present twsim, a simulation framework for comparing headset designs
before building a prototype. It combines three-dimensional acoustic simulations in
CT-derived anatomy with models of moving blood, tissue motion, receiver electronics and
signal processing. Researchers can introduce a known change in local blood echo power and
compare receivers on the same signals without repeating the acoustic simulation. We
simulated a temple-mounted array in 20 head models using a fluid approximation for bone.
In 15 of the 20 models, the filter with the larger standardized response at low
motion performed worse at higher motion. When motion rose
from 0.30 to 0.45 mm/s with blood scattering unchanged, the baseline receiver produced
38\% false alarms. Spatial filtering improved target isolation but raised this rate to
48\%. One second of echo calibration reduced false alarms to 5.6\% with spatial
filtering and 5.3\% without it.
When motion fell from 0.45 to 0.30 mm/s, the mean false-alarm rate stayed below
1\% for all four receivers. A larger rise from 0.30 to 1.00 mm/s produced over
99\% false alarms even after calibration. No complete receiver met the 80\%
mean detection target in five seconds under steady motion. These findings
support testing both directions of motion change alongside target sensitivity.
Absolute sensitivity in people remains unvalidated.
\end{abstract}

\section{Introduction}

Functional ultrasound uses the echoes of moving blood to study changes in brain activity.
A probe against the temple also receives sound reflected by the scalp and skull. Even a
small shift in these strong echoes can change the power in a Doppler band. If movement
coincides with a task, that change can resemble the response of interest. For a fixed
placement and the same test pulses, which receive operations help distinguish a local
increase in blood scattering from movement alone?

\begin{figure}[htbp]
  \centering
  \includegraphics[width=\linewidth]{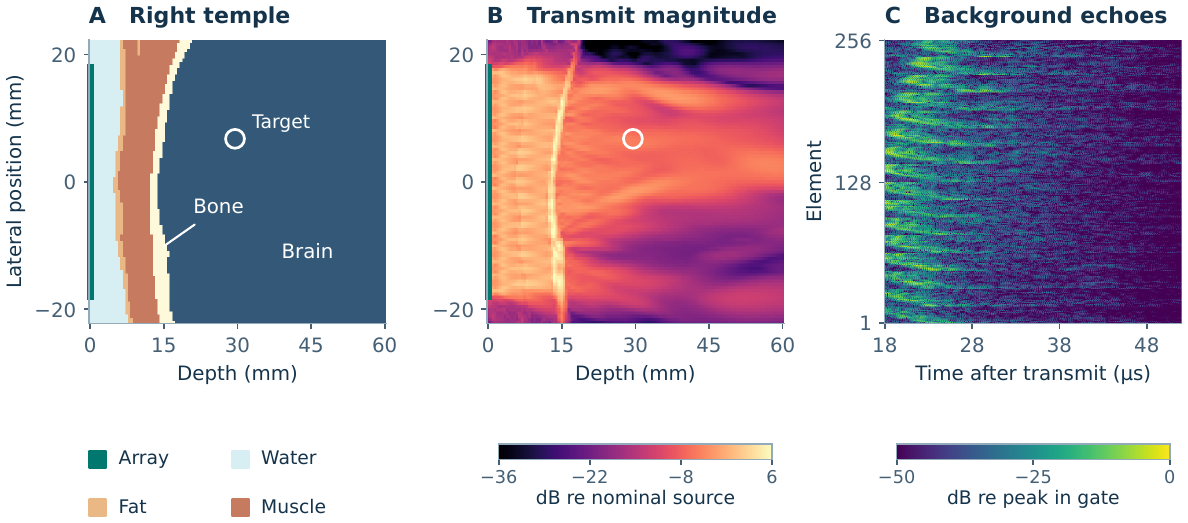}
  \caption{\textbf{Simulated acquisition through the right temporal window.}
    (A) The 36\,mm aperture faces a CT-derived right temporal window in head H1~\cite{hunold}.
    The circle marks the projected target center, 29.5\,mm deep. (B) Half the peak-to-peak
    transmit pressure at 2\,MHz relative to the nominal source. Both sections lie 4\,mm above
    the probe axis. (C) Absolute head-minus-water pressure across all 256 elements, relative
    to the strongest sample in the gate. Local blood and tissue scattering enter after this
    step.}
  \label{fig:window}
\end{figure}

Transmit pressure at the target alone cannot answer this question. Our simulator,
\texttt{twsim}, saves both the transmitted field and the waveform returning to each
element. Figure~\ref{fig:window} shows these quantities for one head model~\cite{hunold}.
We can replay a known local change, hold the background fixed across designs and count
how often movement alone produces the same decision. One worked example starts from an
11.1\,MiB file and reproduces 140 outcomes on a laptop without rerunning the wave solver.

For a wearable brain--computer interface (BCI), we ask whether better spatial isolation
improves detection when the background moves. We prescribe changes in blood echo power
in a small region behind the temple and compare filtering and calibration on matched
inputs. We do not infer neural activity or decode speech.

\subsection{Related work}

Vienneau et al.~\cite{vienneau} measured responses to breath holding through adult skulls
using coded excitation, fixation and motion compensation. That experiment motivates a
motion control for wearable sensing. Its stimulus, hardware and stabilization differ from
the single-pulse system considered here.

BabelBrain~\cite{babel} supports subject-specific transcranial field calculations for
ultrasound delivery. The 3D-FQFlow framework~\cite{flow} models vascular networks,
pulsatile flow and perivascular motion for Doppler simulation. Shalev~\cite{shalev}
studied speech verification and decoding after applying a simulated temple acquisition
model to functional MRI. Here we follow a prescribed local change through a receiver,
including channel rounding, the leakage of moving background echoes and the final
decision. A motion-only control helps separate a possible blood response from behavior
that accompanies the task.

\section{Simulation framework}

\subsection{Reusable acoustic fields and receiver models}

The Python function \texttt{receiver.prepare} converts a head and water field pair into
two matrices and 256 echo traces. Users can start from these saved arrays.
Table~\ref{tab:stages} shows when new fields are required.

\begin{table}[htbp]
  \centering
  \caption{Saved quantities and the cost of changing a design.}
  \label{tab:stages}
  \small
  \renewcommand{\arraystretch}{1.15}
  \begin{tabularx}{\linewidth}{@{}>{\raggedright\arraybackslash}p{29mm} >{\raggedright\arraybackslash}X >{\raggedright\arraybackslash}X@{}}
  \toprule
  \textbf{Stage} &
      \textbf{Saved quantities} &
      \textbf{Effect of a design change}\\
  \midrule
  Anatomy \& probe &
      CT-derived medium, placement, element coordinates and pulse &
      New head, coupling geometry, aperture or transmit pulse requires new
      fields.\\
  3D propagation &
      Local pressure magnitudes and 256 head and water traces &
      A new target within the saved volume needs new receive templates.\\
  Local echoes &
      Site responses, scatterer motion and analog channel sums &
      Change speed, scattering or motion and replay the channels.\\
  Electronics &
      Samples after noise, gain and rounding &
      Change converter resolution and requantize the same analog input.\\
  Processing &
      Complex signals and filtered power by clip &
      Change receive weights on the same digitized events, or rescore clips.\\
  \bottomrule
  \end{tabularx}
\end{table}

Access to the analog signal lets us compare sample-by-sample rounding with a noise
approximation. The simulated sources also let us check how much unwanted signal a receiver
admits. These labels are hidden from the detector. We can therefore compare spatial
selectivity with performance on unlabeled echoes.

\subsection{Anatomy, array and target selection}

We first simulated 216 continuous-wave fields across four heads, nine placements, two
single-element probes and three frequencies. None of the four heads passed the planned
cortical criterion in the 72 cases at 2\,MHz. An array records a different echo at each
element, enabling tests of spatial filtering. Because the target and decision rule also
changed, we cannot attribute differences in sensitivity to the array alone.

We used one computed tomography (CT) head model~\cite{hunold} and 19 paired CT and
T1-weighted magnetic resonance imaging studies from SynthRAD2023~\cite{synth}. All 20 were
development anatomies. Screening excluded four scans with bone defects and three outside a
0.5--5.0\,mm temporal cerebrospinal fluid range. We placed a $36\times36$\,mm array at a
thin right temporal window. Its $16\times16$ elements are 2\,mm squares on a 2.25\,mm
pitch, about 2.92 soft-tissue wavelengths at 2\,MHz.

\begin{figure}[htbp]
  \centering
  \includegraphics[width=\linewidth]{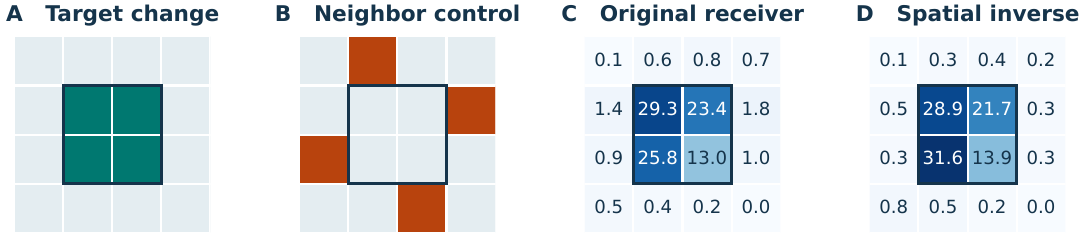}
  \caption{\textbf{Target geometry and spatial mixing.}
    (A--B) Colored sites receive the imposed change. The outlined four sites always define the
    readout. (C--D) Percent of expected blood power contributed by each site in H1 under equal
    independent input powers. The matched receiver and spatial inverse draw 91.5\% and 96.1\%
    from the target, respectively. The inverse retains only 54.9\% of the original target gain
    per unit white-noise gain. Values are rounded.}
  \label{fig:tile}
\end{figure}

A group functional MRI contrast between story and math tasks~\cite{hcp} supplied a coarse
location by proportional mapping of brain bounding boxes. We selected the nearest
$4\times4$ tile labeled entirely as brain, without using acoustic amplitude. Tile centers
lay 27.0--33.5\,mm from the array. The 16 sites have 1.5\,mm pitch at a single depth. Each
represents $1.5\times1.5\times1.375$\,mm of tissue. Four central sites form the
$3\times3$\,mm target. No individual vessels or language areas were reconstructed.
Figure~\ref{fig:tile} shows the target and the contribution of surrounding sites to the
reconstructed signal.

\subsection{Acoustic propagation}

A linear fluid k-Wave calculation~\cite{kwave} used water, fat, muscle, brain and bone
classes. CT-derived bone density $\rho$ in kg/m$^3$ set speed to $1.333\rho+166.7$\,m/s.
We set bone attenuation to 26.6\,dB/cm at 2\,MHz with a frequency exponent of 1.1. This
approximation omits shear and a distinct cerebrospinal fluid layer. The array transmitted
a Gaussian-windowed sinusoid at broadside with a 2\,MHz carrier and an envelope standard
deviation of 0.35\,$\mu$s. We scaled the linear solution from a nominal source pressure of
100\,kPa to 697.5\,kPa for replay at 500 pulses/s. The 0.12\,mm grid used 150\,MHz time
sampling over 78\,$\mu$s. Matched head and water runs shared a reflective backing.

We saved transmit half peak-to-peak magnitude on a 0.5\,mm grid and subtracted the water
waveform from the head waveform at each element. This background $s_e$ includes echoes
from soft-tissue boundaries. For local scatterers we approximated transmit timing by a
plane wave and integrated receive slowness along 64-sample straight paths. The model
retains no angle-dependent transmit phase volume. It does not solve a new return wave for
each blood scatterer.

\subsection{Channel pressure and local scattering}

For element $e$, fast time $t$, pulse $n$ and site $j$, the channel pressure is
\begin{equation}
  \label{eq:channel}
  \begin{aligned}
    x_e(t,n) ={}& s_e(t-\delta_{en})+\epsilon_e(t,n) \\
      &+ \sum_j A_{ej}\,\mathrm{Re}\!\left\{
          \left[T_{jn}+\sqrt{1+u_j}\,B_{jn}\right]
          p(t-\tau_{ej}-b_e)\right\}.
  \end{aligned}
\end{equation}
In Eq.~\eqref{eq:channel}, $T$ and $B$ describe tissue and blood, $p$ is the analytic
Gaussian pulse, $\tau$ the nominal delay, $\delta$ a motion shift and $\epsilon$
electronic noise. Only synthesis uses a smooth, fixed error $b_e$ of 80\,ns root mean
square (RMS) per head. $A_{ej}$ multiplies the local transmit pressure by signed
rectangular-element directivity, inverse range, a scalar return factor and
$\sqrt{0.04\,\eta_b V}$. The return factor is the local head-to-water transmit ratio
capped at 1.5. Applying this single factor to every element omits angle-dependent
transmission losses and critical angles on receive. The scattering scale assumes a 4\% blood fraction, site volume $V$ and
whole-blood backscatter $\eta_b$ at 35\% hematocrit~\cite{shung}. This scale and the
return factor remain uncertain.

We prescribe a fractional step $u_j$ in expected local blood echo power. For example,
$u_j=0.10$ scales amplitude by $\sqrt{1.10}$ inside the target. The other 12 sites retain
their original power. Each site has independent phases $\phi_{jk}$ and projected
velocities $v_{jk}$ drawn uniformly over $\pm8$\,mm/s. They stay fixed for 250 pulses, or
0.5\,s. At carrier $f_0$ and reference speed $c=1540$\,m/s,
\begin{equation}
  \label{eq:blood}
  B_{jn}=\frac{1}{\sqrt{48}}\sum_{k=1}^{48}
    \exp\!\left[i\left(\phi_{jk}+4\pi f_0 v_{jk}t_n/c\right)\right].
\end{equation}
The 48 phasors in Eq.~\eqref{eq:blood} produce fluctuating power even at fixed mean
scattering. A change in velocity alone can move energy across a filter boundary. Neither a
change in $u$ nor the filtered output uniquely specifies cerebral blood volume.

\subsection{Background motion and digitization}

Four smooth motion modes shift the background echoes. Two separate modes rotate the phase
of fixed tissue speckle scaled by the tissue-to-blood backscatter ratio. We draw
independent motion phases at 0.25--3\,Hz and normalize each field to 0.30, 0.45 or
1.00\,mm/s RMS. These stress conditions omit coupled rigid motion and changes in contact.

After resampling to 40\,MS/s, we add independent white noise with variance $k_BT Z F\Delta
f/A$~\cite{winkler}. We use 310.15\,K, 1.48\,MRayl, a 14\,dB system factor, 20\,MHz
bandwidth and 4\,mm$^2$ per element. Each summed sample is rounded once on a signed grid
before beamforming. The positive rail scale is twice the peak background magnitude in the
18--52\,$\mu$s gate, 40.72--260.56\,kPa across heads. The analyzed detection windows
reached at most 4.31\% of that scale. This assumes effective early blanking and gain
recovery.

\section{Receiver evaluation}

\subsection{Spatial selectivity and the measured signal}

Let $R$ have 32 rows, one per real scattering quadrature, and a column for each element
and time sample. Let $W$ contain the eight receive weight vectors for the target. Site $j$
contributes
\begin{equation}
  g_j=\sum_{k\in\{j,j+16\}}\|(RW)_{k,:}\|^2.
\end{equation}
Under equal independent site powers, the expected target fraction is
$\sum_{j\in\mathrm{target}}g_j/\sum_jg_j$. We compute this diagnostic only after fixing
$W$. It uses the known simulation response. The detector sees only the reconstructed
quadratures. Its score is mean squared complex magnitude over the four central sites after
filtering.

\subsection{Paired response and independent detection}

\paragraph{Paired response.} We paired two versions of the same realization and divided
their mean difference in filtered power by the standard deviation across independent
baseline clips. This standardized response $d$ measures contrast relative to variation.
Paired noise cancellation never enters the denominator.

\paragraph{Independent recordings.} A trial uses five baseline and five response clips
with ten distinct seeds. This represents five seconds of sampled evidence assembled from
independent clips. It omits continuous drift and hemodynamic transitions. We compare mean
power over the four central sites. We count all balanced assignments whose increase equals
or exceeds the observed one, including ties. We call a response if at most five of 252
assignments qualify. Under exchangeability this limits false alarms to 1.984\%. A motion
change can invalidate that guarantee.

We require 80\% mean detection and at most 2.275\% mean false alarms. Each head
contributes equally. The 4,096 groupings per head overlap. We report descriptive 95\%
intervals from 4,000 paired head resamples for rate differences. The intervals describe
development-set variation, with no multiplicity adjustment or population coverage claim.

\section{Experiments and results}

\subsection{Experiment 1. Digitizer precision and filter choice under motion}

We first asked whether finer digitization helps preserve a 10\% increase in target power.
Each head and speed contributed 32 independent pairs of half-second clips. We replayed
each analog event through 14-bit, 16-bit and unquantized paths. All paths retained
electronics noise. Matched filtering and signed delay-and-sum reconstruction produced 16
complex time series.

The adaptive filter uses a singular value decomposition (SVD)~\cite{demene} of each
$16\times250$ matrix. It removes successive leading modes while at least half their
Hann-windowed energy lies below 10.39\,Hz, stopping at 14 modes. Each state has a separate
fit. In the first comparison, median $d$ at 0.30\,mm/s rose from 0.00158 to 0.01452 with
finer digitization. Baseline variation fell in all heads, while the raw response increased
in only 12. Improving precision mainly stabilized the background.

\begin{figure}[htbp]
  \centering
  \includegraphics[width=\linewidth]{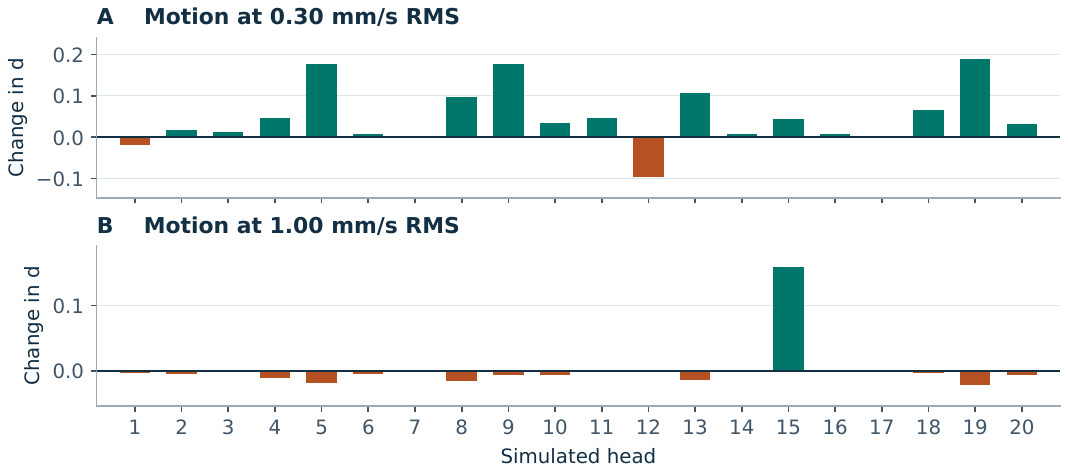}
  \caption{\textbf{Paired filter comparison at 16 bits.}
    Each bar is $d_{\mathrm{tapered}}-d_{\mathrm{adaptive}}$ for one head. The axes have
    different vertical ranges. Fifteen heads switch from favoring the taper to favoring the
    adaptive fit. None switch in the opposite direction.}
  \label{fig:repeat-filter}
\end{figure}

An exploratory analysis implicated leakage at the ends of the clips. We then fixed a
periodic Blackman--Harris taper~\cite{harris} and removed the 11 Fourier bins below
10.39\,Hz in absolute frequency. We compared this filter with the adaptive fit on 32 fresh
pairs per head and speed. The heads, tissue patterns and delay errors stayed fixed.
Figure~\ref{fig:repeat-filter} compares the filters within each head.

The taper gave higher $d$ in 18 of 20 heads at 0.30\,mm/s and three at 1.00\,mm/s. Median
paired differences were $+0.03281$ [0.00967, 0.06303] and $-0.00413$ [$-0.00806$,
$-0.00159$], respectively, resampling heads and paired clips. The low-motion 16-bit
advantage over 14 bits repeated in 16 heads with the adaptive filter and 19 with the
taper. We report medians because individual differences can dominate the mean. At
1.00\,mm/s the mean difference was positive ($+0.00195$) despite the negative
median. These rankings apply to a small tile. They cannot select the minimum converter
precision or a switching speed for a headset.

A fourfold increase in analog gain would give a 14-bit converter the same input step as
the 16-bit path. Constant gain would overload the simulated gate in every head. An
exploratory ramp from 26 to 30\,$\mu$s stayed within range in 17 of 20 heads, including 13
of 15 set aside for this check. Three heads exceeded the rail before the first
reconstruction sample at 34.7\,$\mu$s or later. An electronics test must measure recovery
and settling before treating the two paths as equivalent.

\subsection{Experiment 2. Detection limits along the signal chain}

\begin{figure}[htbp]
  \centering
  \includegraphics[width=\linewidth]{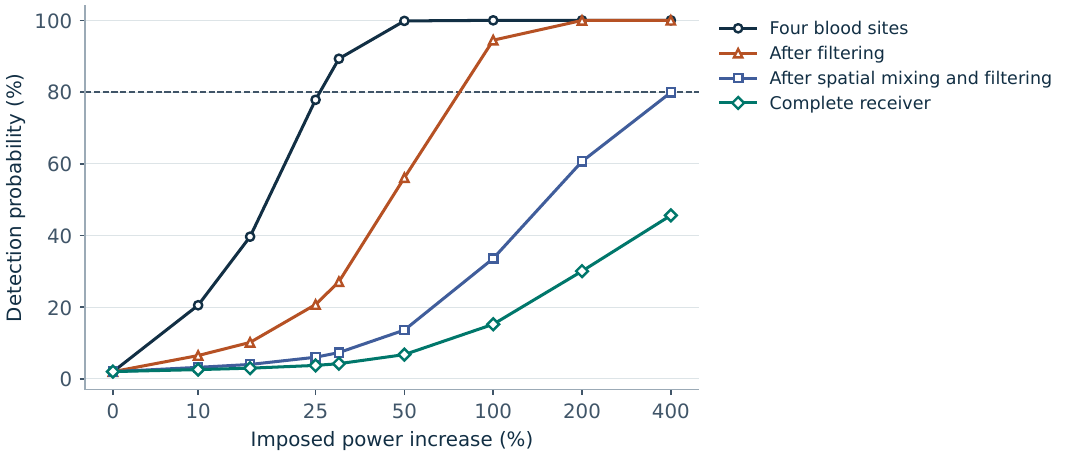}
  \caption{\textbf{Probability of detecting a power increase in five seconds.}
    Points show equal-weight means across 20 heads at 0.30\,mm/s. The horizontal axis is
    linear up to 10\% and logarithmic thereafter. Unlabelled points lie at 15 and 30\%. The
    dashed line marks 80\%. The final curve uses the tapered high-pass filter.}
  \label{fig:blood-reference}
\end{figure}

We applied the five-second rule to 60 clips per head and speed at nine power changes
from zero to $+400\%$ (Figure~\ref{fig:blood-reference}). Starting with the four target
blood signals, we added the tapered high-pass filter, mixing with the other 12 sites,
then the remaining channel terms and 16-bit digitization. Only the final stage uses
signals available to a probe.

The first tested increase to reach 80\% detection was $+30\%$ for blood alone and
$+100\%$ after filtering. With spatial mixing and filtering, $+400\%$ gave 79.90\%
[66.3, 91.7]. The target supplied 9.2--96.5\% of reconstructed blood power. At the
median share of 49.3\%, a 10\% local increase raised expected blood power by only 4.9\%.

At 500 pulses/s and 250 samples, the first retained bin is 12\,Hz. Restricting the
absolute Doppler frequency to 12--24\,Hz raised detection at $+400\%$ from 45.61\% to
58.47\%, a gain of 12.86 percentage points [6.22, 20.07]. At $+10\%$ it gave 2.69\%
detection versus 1.99\% false alarms. The gain over the high-pass filter was only 0.09
points [$-0.07$, 0.25] before rounding. No complete path reached 80\% mean detection.
Eight heads individually crossed at $+400\%$ with the narrow band.

Changing projected velocities to $\pm4$, $\pm8$ and $\pm12$\,mm/s in four heads gave
6.23\%, 65.89\% and 74.45\% detection at $+400\%$ in that band. At the slowest speeds the
largest Doppler shift was 10.39\,Hz. At $\pm8$\,mm/s the largest shift was
20.78\,Hz, just below the chosen upper cutoff. Faster blood can shift signal
outside the band. This dependence on modeled flow rules out treating
the curves as a universal blood-volume threshold.

At steady 1.00\,mm/s, the narrow band called 2.01\% of null trials positive. With a rise
from 0.30 to 1.00\,mm/s and the same unchanged blood, it called every trial positive. The
adaptive filter made no false calls for this rise but called 73.02\% positive for the
opposite shift. A receiver can therefore pass a stationary control at both speeds and fail
when the speeds occur in sequence. This observation motivated the smaller shift in
Experiment 3.

\subsection{Experiment 3. Spatial filtering and echo calibration}

We compared four receivers on the same 16-bit samples in the 12--24\,Hz band. The original
uses the matched receiver. The spatial inverse normalizes its 32 real quadrature columns
to form $D$, computes $D(D^\top D+0.1I)^{-1}$ and restores column scales. Calibration
instead removes four dominant echo shapes from the weights of each element. We fitted
these shapes once per head from two independent 0.5\,s records at 0.30 and 1.00\,mm/s.
Averaging blocks of five frames gave 100 waveforms per element for the SVD. An eight-mode
pilot retained only 1--3\% of target power. We fixed four modes before the new draws.

The primary candidate applied calibration followed by the inverse. We also evaluated
each step alone in secondary comparisons. The two primary tests
were a 10\% target change at steady low motion and a motion rise from 0.30 to 0.45\,mm/s
with unchanged blood. Neither operation used hidden source labels or the delay error. We
generated 30 new seeds per head and reused each at three speeds, giving 1,800 clips. Every
clip supplied a null, three target changes and a control that doubled blood power in four
neighboring sites only.

\begin{figure}[htbp]
  \centering
  \includegraphics[width=\linewidth]{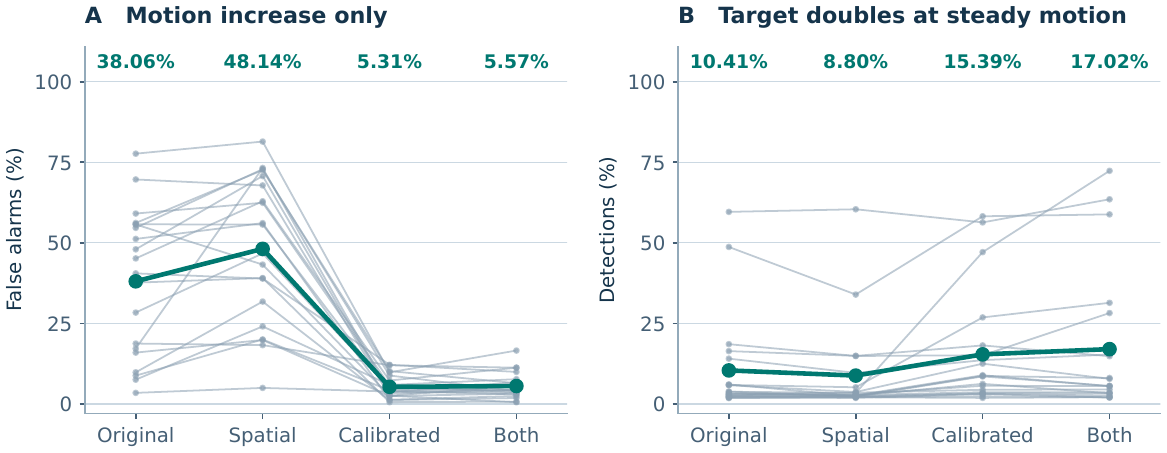}
  \caption{\textbf{Motion-induced false alarms and retention of a large response.}
    Gray traces connect each head. Teal traces and numbers show means. (A) Blood stays
    unchanged as motion rises from 0.30 to 0.45\,mm/s. Lower is better. (B) Target power
    doubles at steady 0.45\,mm/s. Higher is better.}
  \label{fig:decisions}
\end{figure}

Figure~\ref{fig:decisions} compares the motion-only control with a separate stress test in
which target power doubles at steady motion. The latter tests whether a large response
survives processing.

The inverse raised the median expected target share of blood power from 49.30\% to
64.21\%, yet increased motion-induced false alarms by 10.08 points [4.45, 16.71]. The
combined path reduced them by 32.49 points [23.08, 42.19] to 5.57\%. Calibration
alone reduced them by 32.75 points [23.40, 42.33] to 5.31\%. It helped in 19 heads,
but only three met the false-alarm target. When motion slowed from 0.45 to
0.30\,mm/s the original, calibrated and combined receivers gave 0.08\%, 0.77\%
and 0.79\% false alarms. Across 60 disjoint trials of the smaller rise, the
original receiver, spatial inverse, calibration alone and combined path gave 25, 38, 4 and
3 false calls, respectively.

The one-sided decision also missed responses when motion slowed. For a $+400\%$
change as motion fell from 0.45 to 0.30\,mm/s, detection rose from 24.24\% with
the original receiver to 47.15\% with calibration alone. When motion fell from
1.00 to 0.30\,mm/s, all four receivers missed every $+400\%$ trial. In the
opposite direction calibration alone gave 99.23\% false alarms.

At steady 0.30\,mm/s the combined path and original each detected $+10\%$ in 2.66\% of
trials. The paired difference was $-0.002$ points [$-0.20$, 0.18]. At steady 0.45\,mm/s
the combined path gained 6.61 points [1.58, 14.35] for a doubling, with 2.05\% false
alarms. The effect depended on motion. For a $+400\%$ change at steady
0.30\,mm/s, detection fell from 57.66\% to 54.87\% with calibration alone and
50.04\% with both operations. At 0.45\,mm/s, it rose from 32.32\% to 50.36\%
and 46.50\%, respectively. These exploratory comparisons use the new draws
from Experiment 3. The small response remains unresolved.

At low motion, combining both corrections reduced calls for a neighboring doubling from
5.33\% to 3.79\%. At 0.45\,mm/s calibration alone raised neighboring calls
from 3.33\% to 5.16\%. Median target power gain per unit white-noise gain fell
to 58\% of the original for the inverse, 64.5\% for calibration and 38\% for both. The improvement in the difference
between central and neighboring responses was uncertain at 2.04 points [$-1.90$, 7.67]. In
a separate check on H1--H4 we displaced only the background by 0.10\,mm after calibration.
With the smaller motion rise, false calls for calibration alone rose from 4.29\% to
5.24\%. The original receiver rose from 48.45\% to 55.29\%. The calibration
already included faster motion than this test. Across 20 heads the
1.00\,mm/s calibration records had a median RMS displacement of 0.090\,mm. We did not test a large slip,
a change in contact or probe rotation.

\subsection{Sensitivity to shear waves in bone}
\label{sec:shear}

The CT calculations treat bone as a fluid. In skull bone, oblique incidence can
excite shear waves~\cite{white}. To test how this affects the receiver comparison,
we repeated the motion-only test with a flat bone layer 8\,mm from the probe. We held the 256-element aperture, pulse, target, motion,
noise and electronics fixed within each pair. Both arms used a $\pm200$\,kPa range.
The layer had density 1,900\,kg/m$^3$
and longitudinal speed 2,800\,m/s. We changed its shear speed from zero to
1,540\,m/s. For each frequency and incidence angle we matched normal displacement
and traction at both faces, with zero shear traction at the fluid contacts.
Integration over two transverse spatial frequencies gave the pressure at the
target, the reflected signal at each element and the return from each scatterer.
The model included repeated reflections from a planar backing with pressure
reflection coefficient 0.60. Both sides of the layer contained a fluid with
density 1,000\,kg/m$^3$ and sound speed 1,540\,m/s.

The target was 30\,mm deep, centered or displaced by 6 and 3.75\,mm along the
array axes. For each configuration we generated six blocks with independent
calibration recordings and 16 test clips each. Each arm fitted its own calibration.
Within a block we paired the same 4,096 draws of ten distinct clips across arms.
We calculated the reduction in motion-induced false calls from calibration alone,
then subtracted the fluid reduction from the elastic reduction
(Table~\ref{tab:shear}). Intervals use the paired block differences and a Student
$t$ distribution. They describe simulation variability for fixed anatomy, tissue
pattern and receiver delay error.

\begin{table}[htbp]
  \centering
  \caption{\textbf{Motion-only false alarms in the plate model.} Rates (\%) before
    and after calibration. Motion rose from 0.30 to 0.45\,mm/s except in the
    final row, which reverses those speeds on the same clips. The last
    column gives the elastic reduction minus the fluid reduction.}
  \label{tab:shear}
  \small
  \renewcommand{\arraystretch}{1.12}
  \begin{tabular}{@{}lrrr@{}}
    \toprule
    Plate and target & Fluid & Elastic & Change in points [95\% interval]\\
    \midrule
    1.5\,mm, centered & $15.78\to4.93$ & $18.80\to6.16$ & $+1.79\;[-7.80,11.38]$\\
    1.5\,mm, offset & $49.82\to7.64$ & $49.22\to13.86$ & $-6.82\;[-27.51,13.88]$\\
    4\,mm, centered & $0.04\to0.16$ & $0.10\to0.31$ & $-0.09\;[-0.67,0.50]$\\
    4\,mm, offset & $12.95\to1.25$ & $2.81\to0.50$ & $-9.39\;[-20.25,1.48]$\\
    \midrule
    4\,mm, offset, repeat & $10.31\to0.03$ & $2.50\to1.13$ & $-8.91\;[-15.84,-1.98]$\\
    Repeat, motion falls & $0.97\to14.92$ & $1.99\to5.73$ & $+10.22\;[5.46,14.98]$\\
    \bottomrule
  \end{tabular}
\end{table}

All four initial intervals included zero. We selected the case with the largest
estimated absolute change and repeated it with finer frequency and angular
sampling and twelve fresh blocks. For rising motion, calibration reduced false
calls by 10.28 points in fluid and 1.37 points in elastic bone. An exploratory
check reversed the speeds while keeping the ten clip IDs in their original
positions. Calibration then raised false calls in both arms.

\paragraph{Did the target survive?} In the repeat, calibration retained only
16.01\% of the baseline target power gain with fluid bone and 4.43\% with
elastic bone. We averaged within-block ratios of summed squared target responses.
After normalization by white-noise gain, retention was 36.85\% and 15.99\%.
Detection of a doubling remained near 2\%. The centered 4\,mm plate retained
even less target gain (3.94\% and 1.35\%). Both thin-plate placements retained
over 93\%. A low false-alarm rate for rising motion can coexist with very
little sensitivity to blood.

\paragraph{Did digitization matter?} We replayed all twelve repeat blocks and
read the same noisy test samples immediately before and after 16-bit rounding.
We held the weights fixed from the digitized calibration. Before rounding,
calibrated mean power rose with speed in both arms. After rounding it fell.
With motion decreasing, calibrated false calls were 0.58\% in fluid and
0.47\% in elastic bone before rounding, versus 14.92\% and 5.73\% after
rounding. This exploratory control isolates a rounding effect in one selected
geometry. The plate comparison supplies no correction factor for the 20 heads.

We checked the layer solution against energy conservation, normal-incidence
transmission and an independent receive integral without bone. A separate
two-dimensional finite-difference model missed its 2\,MHz plate tolerance
(0.541\,dB error versus 0.5\,dB allowed). We excluded that model from the
receiver comparison.

\section{Discussion}

\subsection{Component checks against simulations and measurements}

No experiment here measures the full chain behind a moving human temporal bone.
Table~\ref{tab:checks} distinguishes a numerical comparison from two checks against
measured signals.

\begin{table}[htbp]
  \centering
  \caption{Evidence for individual model components.}
  \label{tab:checks}
  \small
  \renewcommand{\arraystretch}{1.15}
  \begin{tabularx}{\linewidth}{@{}>{\raggedright\arraybackslash}p{31mm} >{\raggedright\arraybackslash}X >{\raggedright\arraybackslash}X@{}}
  \toprule
  \textbf{Reference} &
      \textbf{Observation} &
      \textbf{Scope}\\
  \midrule
  Numerical skull benchmark~\cite{aubry} &
      At 500\,kHz, peak error was 1.5\% after water normalization. Focal
      position differed by 0.0\,mm and axial length by 0.27\,mm. &
      Checks agreement with a numerical reference in one case. Does not test a
      physical skull.\\
  \addlinespace
  Hydrophone fields through four skulls~\cite{ucl} &
      Across 0.5, 0.75 and 1\,MHz, mean absolute depth error was 1.42\,mm.
      Pressure and focal-volume errors were 31.1\% and 93.9\%. &
      Depth met the 3\,mm criterion. Pressure and volume missed 20\% and 40\%
      targets. No matched 2\,MHz two-way measurement.\\
  \addlinespace
  Recorded flow chamber~\cite{twente} &
      On 32 frames from one clip, adding independent noise after reconstruction
      overestimated filtered fluid power by 4.35\,dB at 8 bits. &
      Requantization of recorded channels gave the opposite direction.
      Discrepancies were below 0.024\,dB at 10--14 bits. No skull was
      present.\\
  \bottomrule
  \end{tabularx}
\end{table}

We corrected a peak-versus-RMS error in scatterer scaling and replaced cubic delays with
six-point interpolation after eightfold Fourier upsampling. Across sampled traces the
delay discrepancy fell from up to 2.29 times the RMS of ideal 16-bit quantization noise to
below 0.00030 times that reference. The reported comparisons use the corrected
implementation.

\subsection{Implications for wearable receiver design}

We recommend retaining the channel data and an independent motion trace in a prototype.
Calibration should be tested against the original receiver before adopting spatial
unmixing. An apparent gain in spatial selectivity does not protect the decision against
background motion. At 1.00\,mm/s calibration reduced the median background-to-blood power
ratio from 714 to 65 in an exploratory source replay. Background echoes still dominated
interference in 17 heads.

Calibration adds 500 pulses per placement to the 2,500 test pulses. With six seconds total
at 0.30\,mm/s, the original receiver used six clips per state and detected a doubling in
22.99\% of trials. The combined receiver used one second to calibrate and reached 18.54\%.
The original had a slightly more permissive cutoff of 21/924. Reusing calibration saves
pulses only while the placement stays stable.

\subsection{Limitations and experimental prediction}

All power changes are synthetic. No measured speech task defines their size or
timing. The independent half-second clips omit drift and hemodynamic delay.
Each head uses one tissue pattern, delay screen and calibration pair, so
differences across heads mix anatomy and random variation.

Calibration and test clips share four spatial patterns of background displacement
and the same frequencies. The receiver fits four waveform modes per element
without access to the displacement patterns. Transfer to other motion patterns
remains untested.

Parallel surfaces can produce coherent reflections. In an exploratory spacing
check, moving the thin plate from 8 to 10\,mm raised the calibrated false-call rate
for the centered elastic case from 7.70\% to 52.71\% in four matched blocks. A
curved skull may behave differently. The plate result in Section~\ref{sec:shear}
motivates a paired elastic check before predicting the magnitude of a receiver
benefit for a particular placement.

One prediction can be tested behind a temporal bone. With flow held constant, raising
measured motion from 0.30 to 0.45\,mm/s should produce fewer false calls with calibration
alone than with the original receiver. A second test would impose a known change in flow.
Both tests should use fixed receiver weights and a previously unseen specimen.
Measure target gain and test both directions of motion change, including
speeds beyond those represented in calibration. Failure to
reproduce the ordering would challenge the design recommendation.

\section{Conclusion}

Across 20 fluid-acoustic head models, spatial filtering improved target isolation but raised the mean
false-alarm rate from 38.06\% to 48.14\% when motion rose from 0.30 to 0.45\,mm/s.
One second of echo calibration reduced the rate to 5.57\% with spatial filtering and
5.31\% without it. Both rates exceeded the design target. No complete receiver reached
80\% mean detection in five seconds for the tested changes at steady motion.
Replaying identical samples in \texttt{twsim} lets designers test motion in both
directions and measure how much target signal survives filtering. Absolute
sensitivity in people remains unvalidated.

\section*{Code and data availability}

The accompanying \texttt{twsim} source distribution includes MIT-licensed code,
per-head tables, plotting scripts, the H1 example and synthetic plate scores. H1 derives from \href{https://creativecommons.org/licenses/by/4.0/}{CC BY 4.0}
data~\cite{hunold}. SynthRAD2023 has
\href{https://creativecommons.org/licenses/by-nc/4.0/}{CC BY-NC 4.0} terms~\cite{synth}.
The distribution excludes scans, full fields and raw CT-study clips. H1 supports receiver replay.
The tables reproduce the cohort figures. Run
\texttt{python examples/shear\_check.py} for the rising-motion rows of
Table~\ref{tab:shear}. Add \texttt{--condition reverse} for the decrease.
Run \texttt{python examples/plate\_controls.py} for target gains and the rounding
comparison.
The accompanying methods note specifies the spectral sampling, backing, attenuation
and numerical checks for the plate experiment.

The H1 example loads a saved receiver, draws 30 clips per speed and calibrates on separate
records. It checks $7\times5\times4$ combinations of motion, perturbation and processing
against archived rates. The command \texttt{python examples/temple\_replay.py} runs this
check from the repository root with the documented dependencies installed.

The example ran offline on an Apple M4 Max in 22\,s with a sampled peak of 354\,MiB. All
140 rates matched exactly. For example, motion alone triggered 69.68\% of original and
2.56\% of calibrated decisions on H1. Repeating the same seeds checks implementation. It
provides no new validation sample.

Reusing 20 head fields and one water reference, two ten-head batches took 209 and 214\,s
with a maximum sampled footprint of 589\,MiB. This excludes field generation. The H1 solve
used a $527\times380\times380$ grid before adding the absorbing layers and ran for 11,700
steps.

\end{document}